\documentclass[letterpaper,conference]{IEEEtran}

\usepackage{amsmath,amssymb}
\usepackage{booktabs}
\usepackage{graphicx}
\usepackage{url}
\usepackage{xcolor}
\usepackage{pgfplots}
\usepackage{eso-pic}
\AddToShipoutPictureFG*{%
  \AtPageLowerLeft{%
    \put(\LenToUnit{0.70in},\LenToUnit{0.22in}){%
      \makebox[0pt][l]{\parbox[b]{7.10in}{%
        \normalfont\fontsize{8}{9.2}\selectfont
        Accepted for publication at the 2027 IEEE International Conference on Semantic Computing (ICSC). \textcopyright~2027 IEEE. Personal use of this material is permitted. Permission from IEEE must be obtained for all other uses, in any current or future media, including reprinting/republishing this material for advertising or promotional purposes, creating new collective works, for resale or redistribution to servers or lists, or reuse of any copyrighted component of this work in other works.\par
      }}%
    }%
  }%
}
\pgfplotsset{compat=1.18}

\newtheorem{lemma}{Lemma}

\begin{document}

\title{Missing Lineage Edges in Analytics DAGs: Severity, Path Redundancy, and Betweenness}

\author{%
\IEEEauthorblockN{Fangyu Lo}
\IEEEauthorblockA{Independent Researcher\\
Bellevue, WA, USA\\
holly860312@gmail.com}
}

\maketitle

\begin{abstract}
Analytics tools use lineage metadata to answer upstream and downstream impact questions. A missing dependency can hide impacts several transformations away. We study one narrow version of this problem: the nonlocal impact of a missing model-to-model lineage edge, modeled by deleting one true edge from a lineage DAG. We define an endpoint-corrected severity measure based on lost reachability, validate it against an independent exact oracle on 1,848 DW-Bench edits and an independent closure-based recomputation on every eligible Spider edge with zero mismatches, and evaluate 467 eligible edges from 30 statically resolvable Spider 2.0-DBT projects. In the 10 projects with model-only depth of at least three, severity is unevenly distributed, with a lower median Gini coefficient than the matched layered-DAG null benchmark. For unnormalized directed edge betweenness $EB(e)$ and lost reachability $L(e)$, we show $0\le EB(e)-L(e)\le M(e)$, where $M(e)$ counts reachable pairs with multiple paths and at least one path through $e$. Across the 10 deeper projects, path multiplicity is strongly associated with the ranking gap between endpoint-corrected severity and betweenness (Spearman $\rho=0.95$, two-sided permutation $p<0.001$). The association remains strong ($\rho=0.93$) after excluding the two graphs with the fewest edges. For practitioners, path multiplicity can help identify projects where betweenness-based verification priorities warrant a check against exact severity.

\end{abstract}

\begin{IEEEkeywords}
data lineage, impact analysis, graph robustness, edge betweenness, dbt
\end{IEEEkeywords}

\section{Introduction}

Systems such as dbt construct model dependency graphs from explicit references, while lineage standards expose dataset and job relationships to downstream tools \cite{dbtref,openlineage}. Repository-level benchmarks such as Spider 2.0 also include project metadata and transformation code \cite{lei2025spider2}. We measure how a missing dependency changes graph-based impact answers.

A catalog may use lineage to answer questions such as which downstream models depend on a changed table or which upstream models a published metric depends on. When a model owner can verify only a few candidate dependencies, an edge-level severity score can guide which ones to check against transformation code. We score edges because each candidate concerns a specific model-to-model dependency, and different edges incident to the same model can affect different impact answers.

We ask: \emph{How much nonlocal impact-analysis error can one missing model-to-model lineage edge induce, and how strongly is path redundancy associated with agreement between exact severity and edge betweenness?}

We define exact nonlocal severity for a deleted true lineage edge, removing effects anchored directly at the edited endpoints so that the measure captures propagation beyond the local edge. The same graph comparison can be read in reverse: if an observed edge is spurious and $G-e$ is the intended graph, the deleted reachability identifies false-positive impact relationships introduced by that edge.

Our contributions are:
\begin{itemize}
\setlength{\itemsep}{1pt}
\setlength{\parskip}{0pt}
\item an answer-level, endpoint-corrected formulation of edge-deletion severity, validated against an independent exact oracle on 1,848/1,848 DW-Bench edits and an independent recomputation on all 467 Spider edges;
\item an explicit multiplicity bound on the difference between lost reachability and directed edge betweenness, with equality in the unique-path regime; and
\item an empirical study of 30 Spider 2.0-DBT projects showing uneven severity, a negative matched-DAG concentration result, and a strong association between path redundancy and betweenness divergence.
\end{itemize}

The main empirical pattern appears when exact severity is compared with directed edge betweenness. In graphs with unique paths, lost reachability and betweenness coincide. With alternate paths, betweenness can assign weight to an edge even when deletion does not disconnect the pair. We formalize that relationship and test whether the same mechanism remains visible after endpoint correction.

\section{Structural Model and Exact Severity}

Let $G=(V,E)$ be a directed acyclic model-lineage graph with edges directed from dependencies to consumers, and let $e=(u,v)\in E$ be an existing edge. Write $R(G)$ for the set of ordered reachable pairs $(s,t)$ with $s\neq t$. Deleting $e$ may remove reachability for some of those pairs. We define
\begin{equation}
L(e)=\left|R(G)\setminus R(G-e)\right|,
\end{equation}
which counts the ordered pairs that are reachable in $G$ but not in $G-e$. It is unnormalized edge pairwise disconnectivity \cite{potapov2008}: $L(e)=|R(G)|\,\mathrm{Dis}(e)$ for $|R(G)|>0$.

Our impact analysis asks both downstream and upstream questions. Each lost pair $(s,t)$ therefore creates two incorrect answer elements: $t$ disappears from the downstream answer anchored at $s$, and $s$ disappears from the upstream answer anchored at $t$. We exclude the downstream query at the edited source $u$ and the upstream query at the edited target $v$. Let $A_u(e)$ count lost pairs sourced at $u$, and let $B_v(e)$ count lost pairs targeting $v$. The endpoint-corrected nonlocal severity is
\begin{equation}
S(e)=2L(e)-A_u(e)-B_v(e).
\end{equation}
An incorrect answer element is one missing model in one set-valued upstream or downstream impact answer. If $(u,v)$ itself is lost, it appears in both endpoint terms and contributes zero to $S(e)$. For example, deleting $u\to v$ in $a\to u\to v\to b$ disconnects four ordered pairs. The remaining answer errors are two missing downstream models for $a$ and two missing upstream models for $b$, giving $S(e)=4$.

\subsection{Betweenness and Lost Reachability}

We use standard unnormalized directed shortest-path edge betweenness \cite{brandes2001,girvan2002}. For each reachable ordered pair $(s,t)$, let $\sigma_{st}$ be the number of shortest directed paths and $\sigma_{st}(e)$ the number containing $e$. Then
\begin{equation}
EB(e)=\sum_{(s,t)\in R(G)}\frac{\sigma_{st}(e)}{\sigma_{st}}.
\end{equation}
Let $M(e)$ count reachable ordered pairs that have multiple distinct directed paths and at least one path through $e$. The paths may share edges.

\begin{lemma}[Path-multiplicity bound]\label{lem:multiplicity}
For each edge $e$,
\begin{equation}
0\le EB(e)-L(e)\le M(e).
\end{equation}
\end{lemma}

\emph{Proof.} For a pair disconnected by deleting $e$, every $s\rightarrow t$ path contains $e$, so every shortest path does too. That pair contributes one to both $L(e)$ and $EB(e)$. A pair that remains connected contributes zero to $L(e)$ and a value in $[0,1]$ to $EB(e)$. Such a pair contributes positively to $EB(e)$ only if some shortest $s\rightarrow t$ path uses $e$. Because it remains connected after deleting $e$, another path avoids $e$. It therefore has multiple paths, at least one through $e$, and is counted in $M(e)$. Summing the pairwise contributions gives the bound. \hfill$\square$

In the unique-path case $M(e)=0$, so $L(e)=EB(e)$. A DAG with at most one directed path between any pair is commonly called a multitree \cite{afshar2022}.

The unique-path guarantee applies to lost reachability $L(e)$. The terms $A_u(e)$ and $B_v(e)$ can change severity rankings even when $L(e)=EB(e)$. Our empirical analysis therefore tests whether path redundancy remains associated with the $S$-versus-$EB$ ranking gap after endpoint correction. Betweenness normalization does not affect the within-project rank correlation used below.

We verified the bound in Lemma~\ref{lem:multiplicity} on all 467 eligible Spider edges across the 30 statically resolvable projects. We also verified on every edge that direct probe-based severity equals $2L(e)-A_u(e)-B_v(e)$ and matches an independent recomputation from transitive closures.

\section{Evaluation Design}

\subsection{Exactness Validation}

We first checked that the implementation reproduces the DW-Bench reference behavior \cite{ahmed2026dwbench} on the unmodified graphs. It matches all 47 TPC-DI items and all 76 AdventureWorks items. We then compared every tested single-edge edit with an independently implemented exact oracle. The two implementations agree on 336/336 TPC-DI edits and 1,512/1,512 AdventureWorks edits, or 1,848/1,848 edits overall. For the Spider corpus, we also recompute every edge's severity from the transitive closures of $G$ and $G-e$, answer set by answer set; it matches on all 467 eligible edges. We use DW-Bench only to validate semantics and exactness.

\subsection{Spider 2.0-DBT Corpus}

Our main structural corpus is Spider 2.0-DBT, a repository-level setting derived from Spider 2.0 \cite{lei2025spider2,spider2repo}. We pin upstream revision \texttt{cafb8673}. Static extraction follows dbt model references, which explicitly create dependency edges between referenced and referencing models \cite{dbtref}. We exclude package-internal models and projects with unresolved references, duplicate model names, or cycles.

We inspect all 69 directories in \texttt{spider2-dbt/examples} (distinct from the benchmark's 68 tasks); 25 had unresolved references, 11 had no model-to-model edges, and 3 had no model SQL files; none was excluded for duplicate names or cycles. We evaluate all 467 model-to-model lineage edges in the remaining 30 projects, deleting one edge at a time. Of those edges, 277 have nonzero nonlocal deletion severity. Ten projects have model-only depth of at least three, seven have depth of at least four, and the largest observed nonlocal severity is 83 incorrect answer elements.

The analyses use different subsets of the 30 eligible projects. The verification-priority analysis includes the 17 projects with at least five model edges and depth of at least two. The matched-null and main redundancy analyses use the 10 projects with model-only depth of at least three. Depth counts edges on a longest directed path. Three edges are needed for a deleted edge to have a predecessor and successor on the same path, so that nonlocal errors can arise on both the upstream and downstream sides (Section~II). We also report the project-level associations for depth at least two and for all eligible projects with defined within-project correlations.

\subsection{Null and Statistical Protocol}

For each of the 10 deeper projects, we generate 200 random matched layered DAGs. Each null graph keeps every node on its observed longest-path layer, so it preserves node count, edge count, depth, and layer sizes. Each node on layer $k>0$ first receives one parent drawn from layer $k-1$, which fixes its layer; the remaining edges are sampled without replacement from lower-to-higher layer pairs. The null does not preserve exact in-degree or out-degree sequences. We compare Gini concentration and the share of total severity carried by the top 10\% of edges.

Project-level path multiplicity $m$ is the fraction of reachable ordered model pairs with at least two distinct directed paths; dynamic programming caps path counts at two because only multiplicity is needed. We correlate this fraction with $1-\rho(S,EB)$ across project directories. Within a project, we average tied ranks and require at least three edges and variation in both rank vectors. We also check sensitivity to the two near-duplicate Workday projects. For the primary depth-$\ge3$ association, the two-sided permutation test uses 10,000 shuffles with seed 20260928. The percentile bootstrap uses 10,000 project resamples with replacement and seed 20260929. We also recompute Spearman correlation after leaving out each project in turn. As robustness checks, we exclude the two projects with fewer than six edges, compare the severity-ranking gap with edge density $|E|/|V|$, and repeat the project-level analysis using the ranking gap for the reachability measure in Lemma~\ref{lem:multiplicity}, $1-\rho(L,EB)$.

\subsection{Selection Scope}

Static resolution fails more often on larger, package-heavy projects. The 30 eligible projects have medians of 10 models and 13 SQL files, and 17/30 contain a package file. The 25 projects excluded because of unresolved references have medians of 17 models and 17 SQL files, and 21/25 contain a package file. The eligible subset therefore should not be treated as representative of all 69 inspected project directories.

\textit{Reproducibility.} All stochastic procedures use fixed seeds. Scripts, expected outputs, and reproduction instructions for the analyses reported in this paper are archived as \texttt{artifact-v1.2} at \url{https://doi.org/10.5281/zenodo.25030105}.

\section{Results}

\begin{table}[t]
\caption{Depth-$\ge3$ projects. Gini is observed/null mean; $m$ is the percentage of reachable pairs with multiple paths. Max is largest $S$; $\rho_S=\rho(S,EB)$ and $\rho_L=\rho(L,EB)$ are Spearman correlations.}
\label{tab:projects}
\centering
\footnotesize
\setlength{\tabcolsep}{1.5pt}
\begin{tabular}{lrrrrrr}
\toprule
Project & $|V|/|E|$ & Max & Gini & $m$\% & $\rho_S$ & $\rho_L$ \\
\midrule
asana001    & 16/19  & 26 & .546/.668 & 18.2 & .957 & .928 \\
jira001     & 18/23  & 52 & .625/.650 & 35.9 & .712 & .669 \\
lever001    & 16/15  & 12 & .467/.638 & 10.5 & .869 & .859 \\
marketo001  & 20/20  & 19 & .509/.542 & 1.6  & .996 & .996 \\
mrr001      & 4/4    & 2  & .583/.522 & 33.3 & .833 & .632 \\
recharge002 & 9/5    & 7  & .429/.375 & 0.0  & 1.000 & 1.000 \\
synthea001  & 91/143 & 83 & .822/.806 & 29.3 & .787 & .749 \\
workday001  & 57/50  & 31 & .595/.728 & 0.9  & .998 & .999 \\
workday002  & 57/48  & 31 & .602/.730 & 0.9  & .998 & .998 \\
zuora001    & 12/12  & 18 & .452/.479 & 21.1 & .876 & .878 \\
\bottomrule
\end{tabular}
\end{table}

\subsection{Severity Concentration Relative to Matched DAGs}

Across the 10 deeper projects, observed Gini is above the matched-null mean in 3 and below it in 7; none exceeds the null 97.5th percentile and three fall below the 2.5th percentile. Median observed Gini is 0.565 versus a median null mean of 0.644. The median top-10\% severity share is 41.9\% observed versus 51.3\% under the null. The matched layered DAGs also show substantial concentration, with higher median concentration on both measures.

\subsection{Redundancy Tracks the Betweenness Gap}

Across the 10 projects,
\begin{equation}
\rho\left(m,\,1-\rho(S,EB)\right)=0.952.
\end{equation}
A two-sided 10,000-shuffle permutation test gives $p<0.001$. The bootstrap 95\% interval is $[0.6875,1.0000]$, and leave-one-project-out values range from 0.9333 to 0.9833. For depth at least two, the association is $\rho=0.991$ ($n=21$), which also covers all eligible projects with defined within-project correlations. Ten of these 21 projects, nine of them depth two, have no multi-path pairs and identical rankings. Of the nine projects excluded from the rank analysis, eight have depth one and constant severity; the remaining one has two edges. Replacing endpoint-corrected severity with lost reachability gives the same project-level correlations for depth $\ge3$, depth $\ge2$, and all eligible projects with defined correlations.

After excluding \texttt{mrr001} and \texttt{recharge002}, whose within-project correlations use only four and five edges, the association remains $\rho=0.93$ across the remaining eight projects.

For \texttt{workday001}, $(\rho_S,\rho_L)=(0.9979,0.9989)$, and for \texttt{workday002}, $(0.9977,0.9981)$. Within the depth-$\ge3$ subset, retaining either Workday graph and excluding the other gives $\rho=0.93$ ($n=9$), and dropping both gives $\rho=0.90$ ($n=8$, exact permutation $p\approx0.005$).

Edge density $|E|/|V|$ is also associated with the $S$ ranking gap ($\rho=0.82$). Multiplicity's association is numerically stronger (0.95 versus 0.82), but these bivariate comparisons do not establish its independent contribution. In the exploratory subset with $m>5\%$, the association remains positive, with a smaller correlation ($\rho=0.77$, $n=6$, exact two-sided $p=0.10$).

Endpoint correction partly offsets the lost-reachability disagreement in several projects, including \texttt{jira001}, \texttt{mrr001}, and \texttt{synthea001}, where $\rho_S>\rho_L$.

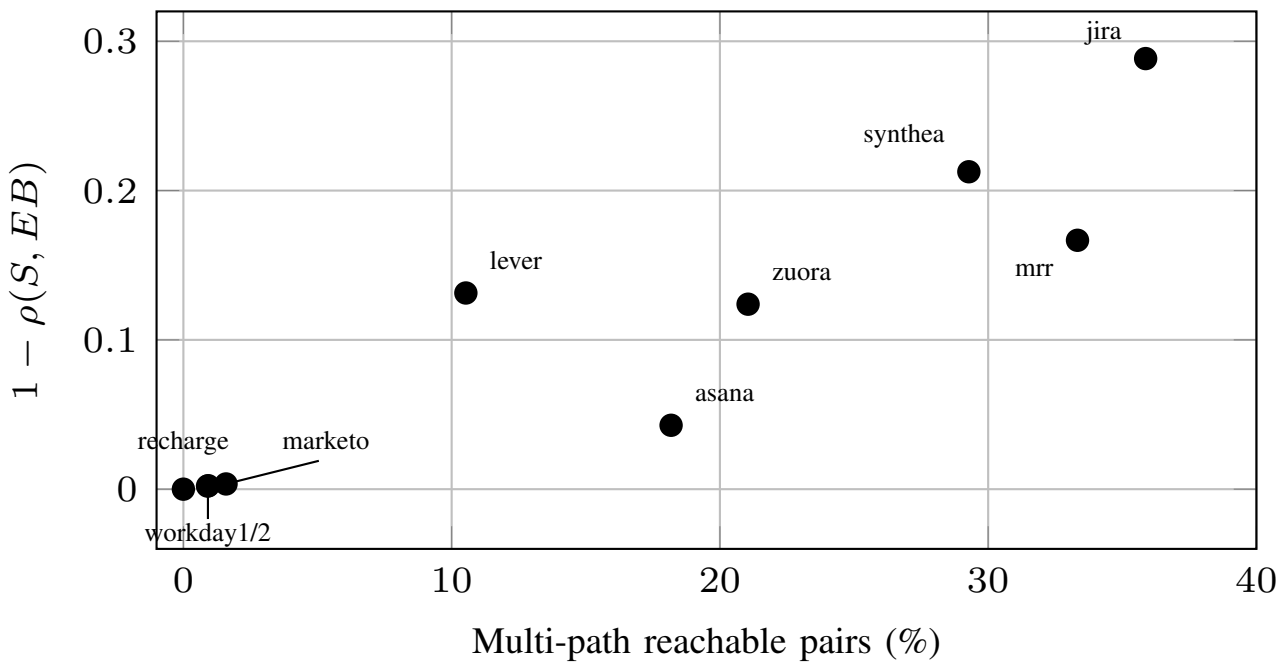
\begin{figure}[t]
\centering
\begin{tikzpicture}
\begin{axis}[
  width=\columnwidth,
  height=0.58\columnwidth,
  xlabel={Multi-path reachable pairs (\%)},
  ylabel={$1-\rho(S,EB)$},
  xmin=-1, xmax=40,
  ymin=-0.04, ymax=0.32,
  grid=both,
  tick label style={font=\scriptsize},
  label style={font=\scriptsize},
  clip=false
]
\addplot[only marks,mark=*] coordinates {
  (18.18,0.0428)
  (35.87,0.2884)
  (10.53,0.1314)
  (1.59,0.0035)
  (33.33,0.1667)
  (0.00,0.0000)
  (29.28,0.2126)
  (0.90,0.0021)
  (0.93,0.0023)
  (21.05,0.1239)
};
\node[font=\tiny,anchor=south west,xshift=1pt,yshift=1pt] at (axis cs:18.18,0.0428) {asana};
\node[font=\tiny,anchor=south east,xshift=-1pt,yshift=-1pt] at (axis cs:35.87,0.2884) {jira};
\node[font=\tiny,anchor=south west,xshift=1pt,yshift=1pt] at (axis cs:10.53,0.1314) {lever};
\node[font=\tiny,anchor=south west] at (axis cs:3.0,0.014) {marketo};
\draw[-,thin] (axis cs:5.05,0.019) -- (axis cs:1.59,0.0035);
\node[font=\tiny,anchor=north east,xshift=-1pt,yshift=-1pt] at (axis cs:33.33,0.1667) {mrr};
\node[font=\tiny,anchor=south,xshift=0pt,yshift=3pt] at (axis cs:0.00,0.0000) {recharge};
\node[font=\tiny,anchor=south east,xshift=-1pt,yshift=1pt] at (axis cs:29.28,0.2126) {synthea};
\node[font=\tiny,anchor=north] at (axis cs:0.915,-0.010) {workday1/2};
\draw[-,thin] (axis cs:0.915,-0.020) -- (axis cs:0.915,0.0022);
\node[font=\tiny,anchor=south west,xshift=1pt,yshift=1pt] at (axis cs:21.05,0.1239) {zuora};
\end{axis}
\end{tikzpicture}
\caption{Path redundancy and the gap between endpoint-corrected severity and betweenness rankings.}
\label{fig:redundancy}
\end{figure}

\subsection{Verification Priority}

In the secondary 17-project analysis, median $\rho(S,EB)$ is 0.998. Severity coverage is the selected edges' share of total $S$ under equal error probabilities. The 10\% budget selects $\max(1,\lceil0.1|E|\rceil)$ edges. Betweenness uses exact rational scores and fills any remaining slots at the cutoff uniformly within the tie group. Each tied edge contributes its severity weighted by the fraction of the group selected. Expected betweenness coverage equals the coverage of exact-severity ranking in 13 of 17 projects. The mean exact-severity advantage is 0.74 percentage points, the median is zero, and the largest advantage is 4.77 points. Under the studied audit conditions, standalone betweenness achieves severity coverage close to that of exact ranking.

\section{Related Work}

Data provenance distinguishes why- and where-provenance \cite{buneman2001}; uncertain databases likewise associate lineage with data uncertainty \cite{benjelloun2006}. Here, the dependency graph itself is incomplete, and the outcome is a set-valued impact answer. Software impact analysis \cite{lehnert2011}, erroneous build dependencies \cite{fan2020}, dynamic reachability \cite{roditty2016}, and dominators \cite{lengauer1979} provide complementary perspectives on dependency errors.

Potapov et al.~\cite{potapov2008} define disconnectivity for vertices and edges and contrast it with betweenness in biological networks. Our $L$ is that measure before normalization; our contribution is to account for nonlocal upstream/downstream answer errors, bound the betweenness gap by path multiplicity, and evaluate these quantities on analytics lineage graphs. Betweenness captures shortest-path participation \cite{brandes2001,girvan2002}, while recent enterprise-lineage work addresses dependency recovery from transformation code \cite{yin2025schema}. Our static dbt study instead examines errors induced by individual model-dependency edits.

\section{Discussion and Conclusion}

Exact severity measures how a dependency error changes an impact answer. Severity is unevenly distributed, but not unusually concentrated relative to matched layered DAGs. Betweenness offers a reusable graph score whose agreement with exact severity varies with alternate-path redundancy. In the fixed-budget audit, the modest expected coverage loss supports betweenness as an initial verification-priority proxy.

\textit{Operational use.} A catalog audit can prioritize observed, potentially spurious edges. For a missing-edge candidate identified from transformation code, a model owner can count the nonlocal answer elements that adding the edge would recover. On an unweighted DAG, all-edge betweenness takes $O(|V||E|)$ using Brandes' algorithm; capped path counting from each node computes project multiplicity in $O(|V|(|V|+|E|))$. Exact severity instead compares reachability before and after each deletion. Multiplicity can flag when to check proxy rankings against exact severity. The additive structural proxy omits query frequency, business importance, heterogeneous error likelihood, and verification effort. These results do not establish a multiplicity threshold or deployment speedups.

The evaluation covers structural model-level lineage. Column lineage, predicate semantics, metric definitions, dynamic SQL, runtime lineage, and agent performance are outside its scope. The Spider analysis includes only 30 statically resolvable projects, and excluded projects are larger and more package-heavy. The main redundancy analysis has 10 project-level observations. Its association survives exclusion of the two graphs with the fewest edges. The multiplicity and density results describe bivariate associations across a small sample. The layered-DAG null preserves graph size, edge count, depth, and layer sizes, but not exact degree sequences, sink counts, or weak-connectivity structure.

For a deleted edge, lost reachability is at most its unnormalized directed betweenness. Across the studied projects, greater path multiplicity is associated with larger gaps between betweenness and endpoint-corrected severity rankings.

\bibliographystyle{IEEEtran}
\bibliography{references}

\end{document}